%% file: main.tex
\documentclass[lettersize,journal]{IEEEtran}
\usepackage{amsmath,amssymb,amsfonts}
\usepackage{graphicx}
\usepackage{booktabs}
\usepackage[nocompress]{cite}
\usepackage{hyperref}
\usepackage{xurl}
\usepackage{textcomp}
\usepackage{xspace}
\usepackage{xcolor}
\usepackage{multirow}
\usepackage{enumitem}
\usepackage[ruled,linesnumbered,vlined]{algorithm2e}
\usepackage[noend]{algpseudocode}
\usepackage{setspace}
\usepackage{makecell}
\usepackage{wasysym}
\usepackage{threeparttable}
\usepackage{fvextra}
\DefineVerbatimEnvironment{MintedVerbatim}{Verbatim}{}
\input{minted-cache/pastie-style.tex}

\usepackage{tcolorbox} 
\usepackage[caption=false,font=normalsize,labelfont=sf,textfont=sf]{subfig}

\newcommand{\tool}{\textsc{\textbf{Vegeta}}\xspace}

\def\BibTeX{{\rm B\kern-.05em{\sc i\kern-.025em b}\kern-.08em
    T\kern-.1667em\lower.7ex\hbox{E}\kern-.125emX}}

\begin{document}

\title{Practical Binary 1-day
Vulnerability Discovery via Binary-to-Source Code Matching}


\author{Zhipeng~Xue, Zhijie~Liu, Zhipeng~Gao,
Yutian~Tang, Ling~Jiang, Sen~Nie, and~Shi~Wu%
\thanks{
This work was supported by the Open Research Fund of The State Key Laboratory of Blockchain and Data Security,Zhejiang University.
\textit{(Zhipeng Xue and Zhijie Liu are co-first authors. Corresponding author: Zhipeng Gao.)}

Zhipeng Xue and Zhipeng Gao are with The State Key Laboratory of Blockchain and Data Security, Zhejiang University, Hangzhou, China.
(e-mail: zhipengxue@zju.edu.cn; zhipeng.gao@zju.edu.cn).

Zhijie Liu is with the School of Information
Science and Technology, ShanghaiTech University, Shanghai, China.
(e-mail: liuzhj2022@shanghaitech.edu.cn).

Yutian Tang is with the School of Computing
Science, University of Glasgow, Glasgow, United Kingdom.
(e-mail: yutian.tang@glasgow.ac.uk).

Ling Jiang, Sen Nie, and Shi Wu are with
Tencent Security Keen Lab, Shanghai, China.
(e-mail: leviljiang@tencent.com; snie@tencent.com; shiwu@tencent.com).
}}

\markboth{Journal of \LaTeX\ Class Files,~Vol.~14, No.~8, August~2021}%
{Shell \MakeLowercase{\textit{et al.}}: A Sample Article Using IEEEtran.cls for IEEE Journals}


\maketitle
\begin{abstract}
\input{sections/0-abstract}
\end{abstract}


\input{sections/1-introduction}
\input{sections/2-background}
\input{sections/3-approach}
\input{sections/4-evaluation}
\input{sections/5-case_study}
\input{sections/6-Discussion}
\input{sections/7-related_work}
\input{sections/8-conclusion}

\bibliographystyle{IEEEtran}
\bibliography{main}

\vfill

\end{document}

%% file: sections/0-abstract.tex
Detecting vulnerabilities in binary code, such as third-party library packages, is an important task, because many software applications are distributed without source code and only release stripped binary packages. 
Previous studies achieved promising performance on this task by employing the \textit{binary-to-binary} matching techniques. 
However, \textit{binary-to-binary} matching heavily relies on the availability of a binary vulnerability database, which is hard to obtain and update. 
For example, the newest binary vulnerability database was constructed in 2025 and only contains around 600 CVEs, severely limiting its practical usage.  
To address the shortcomings of \textit{binary-to-binary} matching methods, in this study, we propose a \textit{binary-to-source} vulnerability detection approach, \tool, to detect binary vulnerabilities by directly matching binary functions to the CVE-related source code. 
Specifically, \tool first trains a binary-to-source alignment model to retrieve possible vulnerabilities for the binary functions. 
Following that, it uses a context-aware vulnerability filter to alleviate the false positive problem and uses an LLM-based validator to further distinguish patched and unpatched cases. 
The evaluation results demonstrate that \tool outperforms the state-of-the-art baseline, BinaryAI, by 25.0\%, 9.5\%, and 18.0\% in Precision, Recall, and F1 score, respectively.
Our practical case study shows that \tool successfully detects two newly exploited vulnerabilities, highlighting its practicality and effectiveness in real-world applications. 

%% file: sections/1-introduction.tex
\section{Introduction}
\IEEEPARstart{T}{hird-party} libraries (TPLs) are a fundamental part of modern software development, reducing the need for reinventing wheels and improving overall development efficiency.
However, despite these benefits, TPLs also introduce security risks, as they may contain vulnerabilities~\cite{zhang2023mitigating, harzevili2023characterizing, zhao2023software}.
With the widespread use of TPLs, a single vulnerability within TPLs can potentially affect thousands of software applications. 
For instance, the Heartbleed bug (CVE-2014-0160), discovered in OpenSSL cryptographic library impacted around 55\% of popular HTTPS websites worldwide~\cite{durumeric2014matter}.
Given the severe impact of these vulnerabilities, identifying security issues in TPLs has become a critical task. 
This task becomes even more challenging when artifacts do not provide source code and only release stripped binary packages in practice.

To detect vulnerabilities in TPLs binary code, researchers have explored advanced binary analysis and reverse engineering techniques~\cite{wang2024cebin, xu2020patch}. 
A typical workflow is \textit{binary-to-binary} matching framework. 
The basic idea is to search for binary code patterns similar to known bug patterns. 
Particularly, it involves decompiling a binary file, extracting functions and then checking their similarity with a database of known binary vulnerabilities. 
If the similarity score is above a pre-defined threshold, then a potential vulnerability is identified and pinpointed regarding the binary file. 
However, this \textit{binary-to-binary} matching view detect vulnerabilities has the following limitations.

\textbf{Firstly, the binary vulnerability database is hard to build.}
Different from source code, labeling a vulnerability in binary code is a complicated and time-consuming process. 
For a given CVE, developers first need to locate the affected functions of this CVE, then they must patch these vulnerable functions and compile the project before and after patching. 
Finally, these affected functions need to be extracted from the compiled binary file and being labeled as vulnerable. 
Moreover, variations in compiler optimizations, architectures, and compilation settings can lead to different binary representations, even for the same source code, which further complicates the process of labeling vulnerabilities at the binary code level. 
Therefore, constructing a high-quality binary vulnerability database requires extensive manual efforts, specialized expertise, and a carefully managed compiling pipeline. 
These factors severely limit the scalability of the binary vulnerability database constructed in previous studies~\cite{xiao2021viva, xu2023patchdiscovery}, which only includes about 500 vulnerable binary functions.

\textbf{Secondly}, given the complexities of constructing and maintaining the binary vulnerability database, \textbf{relying on it as a bug reference database makes it difficult to keep up with the newly and rapidly disclosed CVEs every day.} 
According to the National Vulnerability Database (NVD)~\cite{nvd}, about 110 CVEs were disclosed every day in 2024, and each CVE requires extensive manual efforts to extract and label corresponding binary functions. 
Therefore, it is very difficult to keep the binary vulnerability database updated in a timely manner. 
As a result, the \textit{binary-to-binary} matching approach can hardly identify newly exposed vulnerabilities, which can be too late and costly and compromise software security.

Given the aforementioned constraints, there is a need for a more adaptive and scalable way of detecting vulnerabilities in binary code. 
Since CVEs are disclosed with source code, one intuitive way to achieve this goal is to replace the binary vulnerability database with the source-code vulnerability database, thereby transforming the task from a \textit{binary-to-binary} matching problem to a \textit{binary-to-source} matching problem. 
In this way, once a newly emerging CVE is exposed, we can promptly add its source code to the vulnerability database and discover the corresponding vulnerable binary functions. 
This shift not only reduces the extensive efforts of binary database updates but also enables a more dynamic and timely detection mechanism. 
Therefore, in this study we try to detect vulnerabilities in binary code by directly matching them against a source-code vulnerability database.
To achieve this goal, several challenges need to be addressed:

\textbf{Challenge 1: Discrepancy between Binary and Source Code.} 
When we have the CVE source code, our goal is to know whether its corresponding binary code is included in a binary file, which refers to a \textit{binary-to-source} matching task. 
This task is difficult because of the large discrepancy between source code and binary code. 
The source code compilation can cause various transformations (e.g., instruction reordering, compiler optimization) and information loss (e.g., symbol elimination). 
On the contrary, the decompilation of binary code to pseudo-code also loses original code structures and semantics, such disparity makes \textit{binary-to-source} matching a challenging task. 
Moreover, given the same source code, different compilation settings (e.g., compilers and optimization levels) can generate vastly different binary code. 
As a result, even if the source code vulnerability is known, its compiled binary code may vary significantly.

\textbf{Challenge 2: Sensitivity of Threshold Selection.} 
To detect vulnerabilities in a given binary file, each binary function is queried against the vulnerability database by similarity checking. 
Previous studies~\cite{yang2023towards,luo2023vulhawk} identified the vulnerability by selecting a pre-defined threshold. 
If the computed similarity score exceeds the pre-defined threshold, then the binary function is classified as vulnerable. 
However, this kind of similarity checking approach is highly sensitive to the threshold selection. 
A minor change of the threshold can produce a significant number of false positives or false negatives. 
Moreover, the optimal threshold determination heavily relies on CVE types. 
A pre-defined threshold that works well for one type of vulnerability can be ineffective for another, making it difficult to generalize in real-world CVE settings. 

\textbf{Challenge 3: Patched Vulnerability Recognition.}
Patched vulnerabilities lead to false positives, where vulnerabilities are incorrectly reported despite having been addressed. 
Current embedding-based approaches~\cite{wang2024cebin} can detect vulnerabilities ``similar'' to known bugs, however, it can hardly distinguish these already patched vulnerabilities from those unpatched ones, because these patches only change a small proportion of the original code. 

To address the aforementioned challenges, we propose a framework, named \tool (\textbf{\underline{V}}ulnerability \textbf{\underline{E}}xposure \textbf{\underline{G}}uided by binary-to-source \textbf{\underline{E}}mbedding \textbf{\underline{T}}ransfer and \textbf{\underline{A}}lignment
), to detect binary vulnerabilities by referring to vulnerable source code.
\tool is divided into three stages: Vulnerability Encoding, Vulnerability Filtering and Vulnerability Validation. 
1) In the vulnerability encoding stage, we fine-tuned an alignment model (i.e., ModernBert~\cite{warner2024smarter}) to match the source code and its corresponding binary code embeddings. 
To alleviate the mismatch problem of Challenge 1 caused by different compilation settings, we fine-tuned the model with a novel loss function, which incorporates both \textit{binary-to-source} and \textit{binary-to-binary} losses. 
After training, the vulnerable source code and its binary code can be encoded into vector spaces that are close to each other. 
Given source code vulnerabilities, corresponding binary vulnerabilities can be retrieved effectively; 
2) In the second stage of vulnerability filtering, to solve the second challenge of threshold selection, we proposed a heuristic filter to automatically filter out incorrectly fetched candidates. 
The heuristic filter can significantly narrow down the potential vulnerability candidates without solely relying on a specified threshold. 
3) In the third stage of vulnerability validation, inspired by the great potential of code understanding of LLMs (Large Language Models), we proposed an LLM-based validator to further distinguish the patched and unpatched vulnerabilities.

In this paper, we evaluate the effectiveness of \tool using two existing binary vulnerability datasets, BinXray~\cite{xu2020patch} and PS3~\cite{zhan2024ps3}, which involve more than 500 CVEs with various compilation settings. 
The evaluation results demonstrate that \tool\ outperforms all baseline methods. 
Specifically, it surpasses the state-of-the-art binary vulnerability detection tool, BinaryAI, by 11.3\% and 18.0\% in terms of F1 score on the BinXray and PS3 datasets, respectively. 
Moreover, \tool achieves function-level vulnerability detection with a Recall@5 exceeding 90\% on both datasets, indicating its effectiveness in assisting developers with locating and verifying vulnerabilities with only a few investigations. 
Notably, beyond the small scale of CVEs in the test set, we constructed a source-code vulnerability database comprising over 7,000 CVEs. 
The case study on the newly exploited vulnerabilities, CVE-2024-46981 and CVE-2024-51741, further demonstrates the scalability and practical value of \tool.
In summary, this paper makes the following contributions:
\begin{itemize}[leftmargin = *]
    \item 
    In this study, we propose a novel task of detecting binary vulnerabilities by directly using source code as references. 
    To the best of our knowledge, this is the first study to apply \textit{source-to-binary} matching techniques to function-level, fine-grained vulnerability detection.
    This newly introduced pipeline can quickly identify binary vulnerabilities once CVEs are exposed.

    \item We propose a framework, \tool, for binary vulnerability detection according to source code matching. 
    It consists of three stages, which address the challenge of \textit{binary-to-source} matching, threshold selection and patched code recognition. 
    Our approach significantly outperforms a set of baselines, verifying the effectiveness of our approach on this task. 

    \item We choose two disclosed CVEs from our database and use our approach to successfully identify the vulnerability in all test binary files, which further confirmed the practical value of our research.  

    \item We have released our replication package~\cite{replication}, including source code and dataset, to facilitate follow-up work.
\end{itemize}

%% file: sections/2-background.tex
\section{Background and Motivation}

\subsection{SCA-based Vulnerability Detection}
The binary software composition analysis (SCA) tools are commonly used in industry for detecting vulnerabilities in binaries~\cite{jiang2024binaryai,cve-bin-tool}. 
These tools first identify the third-party library (TPL) components within a binary and then assess whether any of these libraries are affected by vulnerabilities documented in the National Vulnerability Database (NVD).
Despite their widespread use, SCA-based tools suffer from several critical limitations.

\textbf{Inaccurate version identification leading to false positives.} 
SCA-based tools rely heavily on detecting the precise version of TPLs embedded in a binary to determine whether known vulnerabilities are present. 
However, in practice, adjacent versions, especially bug-fix releases, often differ only slightly, making them particularly difficult to distinguish.
For example, \textit{OpenSSL 1.1.0a} only fixes four vulnerabilities compared to \textit{OpenSSL 1.1.0}~\cite{openssl110a}. If a binary actually uses \textit{OpenSSL 1.1.0a} but the SCA tool misidentifies it as \textit{OpenSSL 1.1.0}, the tool may incorrectly report these patched vulnerabilities, resulting in false positives.

\textbf{Dependence on coarse-grained vulnerability documentation.}
The effectiveness of SCA-based tools is tightly coupled with the quality and completeness of vulnerability data in the NVD. TPLs that have undocumented vulnerabilities, or whose affected versions are incompletely specified, may go undetected~\cite{nguyen2013reliability, wu2024vision}.
For instance, in our case study (Sec.~\ref{sec:case}), BinaryAI successfully detected the version of the TPL \texttt{valkey} but failed to report the vulnerability because the NVD does not specify the affected versions. This reliance on external documentation inherently limits the tools’ detection coverage and makes them less reliable in practice.

\textbf{Limited ability to localize and verify patched vulnerabilities.}
SCA-based methods can only perform coarse-grained assessments to determine whether a binary is associated with known vulnerable versions of a library. They lack the capability to precisely localize the specific vulnerable binary function, making it difficult to verify whether a reported vulnerability is truly present or has already been patched by developers.

\subsection{Binary-to-binary Vulnerability Detection}
The binary-to-binary-based approach has been utilized for fine-grained, function-level vulnerability detection. 
While these methods have demonstrated great potential in binary vulnerability detection, their practical applicability remains limited due to the small size and poor scalability of existing binary vulnerability databases.
Table~\ref{tab:moti_repo} presents the detailed size of binary vulnerability databases in recent binary-to-binary vulnerability detection approaches. 

\begin{table}
\centering
\caption{The details of binary vulnerability databases}
\label{tab:moti_repo}
\begin{tabular}{lcccc}
\toprule
\multirow{2}{*}{Work} & \multirow{2}{*}{CVEs(\#)} & \multicolumn{2}{c}{Resources} & \\
\cmidrule(lr){3-4}
 & & Projects(\#) & Versions(\#) \\
\midrule
BinXray~\cite{xu2020patch} & 479 & 12 & 187 \\
PS3~\cite{zhan2024ps3} & 62 & 4 & 846 \\
ROBIN~\cite{yang2023towards} & 287 & 10 & 209  \\
CEBin~\cite{wang2024cebin} & 187 & 5 & -  \\
Viva~\cite{xiao2021viva} & 564 & 7 & 336 \\
PatchDiscovery~\cite{xu2023patchdiscovery} & 524 & 12 & 185 \\
BinPool~\cite{arasteh2025binpool} & 603 & 162 & - \\
\bottomrule
\end{tabular}
\end{table}

As shown in Table~\ref{tab:moti_repo}, \textbf{existing binary vulnerability databases are relatively small in scale}. 
For example, CEBin~\cite{wang2024cebin} includes only 187 CVEs gathered from five projects, while the largest repository, Viva~\cite{xiao2021viva}, collected 564 CVEs from seven projects and 336 versions.
\textbf{In contrast, the total number of known vulnerabilities is over 200K~\cite{nvd}, which is nearly 600 times greater than the number of CVEs covered by Viva}.
Scaling up binary vulnerability databases remains a significant challenge. 
For instance, for each vulnerability collected, developers need to manually compile the vulnerable and patched versions of the project and extract the vulnerable and patched functions from the compiled binary code. 
However, manually compiling source code and extracting binary code are time-consuming and error-prone. 
The complicated compiling and building process severely impacts the successful ratio of getting the binary artifact~\cite{xue2023acwrecommender, silva2024gitbug}. 
For example, the GitBug-Java~\cite{silva2024gitbug} selected 66,042 Java projects for analysis but ultimately successfully executed tests on merely 228 of them.

Moreover, \textbf{existing binary vulnerability databases are hard to update.}
The emerging vulnerabilities are increasing rapidly. 
For example, in 2024 alone, more than 40K new vulnerabilities have been assigned CVE IDs~\cite{nvd}, averaging around 110 new vulnerabilities per day. 
Maintaining and updating the aforementioned binary vulnerability databases with the newly disclosed CVEs is very difficult, if not impossible. 
The above newest vulnerability database was constructed in 2025, which means all vulnerabilities exposed after this time are unable to be discovered by the \textit{binary-to-binary} detection approaches. 

%% file: sections/3-approach.tex
\begin{figure*}
    \centering
\includegraphics[width=0.9\textwidth]{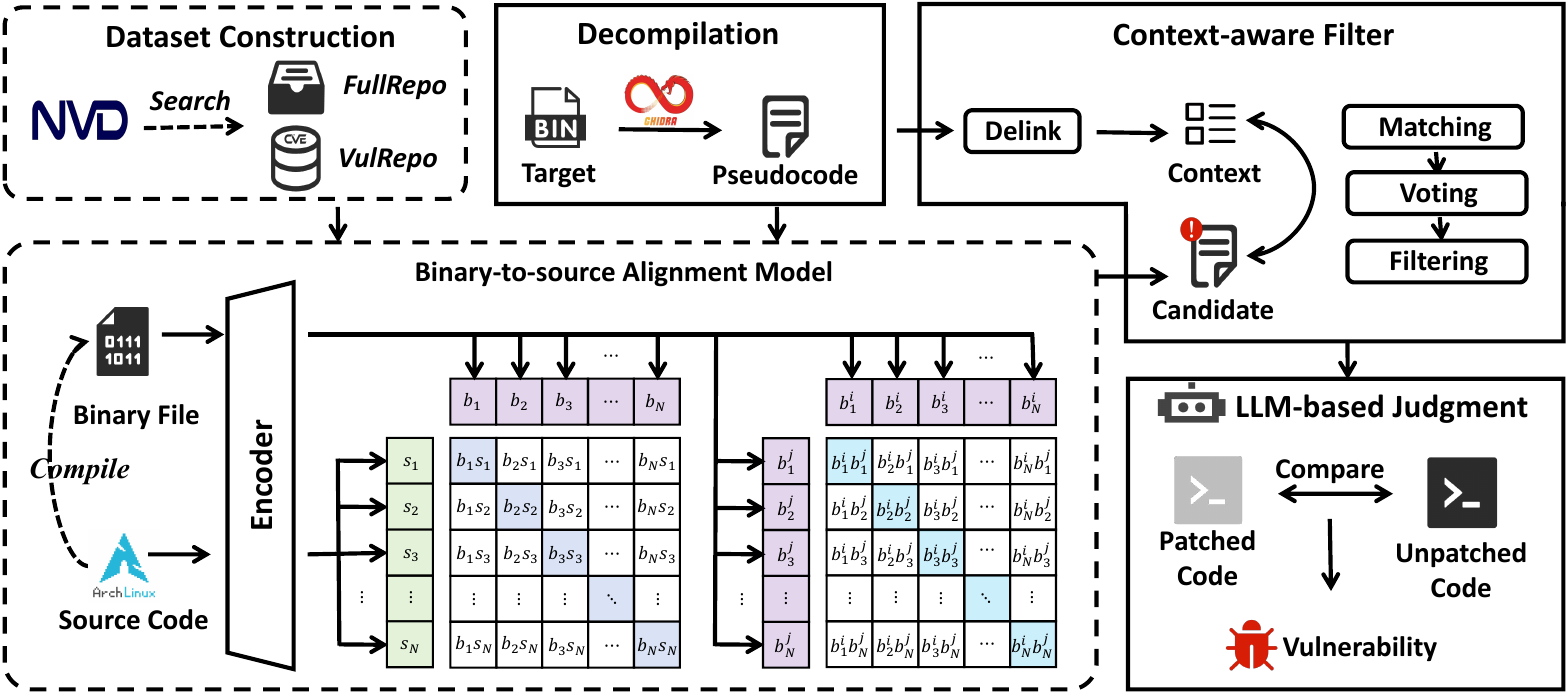}
    \caption{The Workflow of \tool}
    \label{fig:overall}
\end{figure*}

\section{Approach}
In this study, we propose \tool, a binary-to-source vulnerability detection framework. 
As illustrated in Figure~\ref{fig:overall}, \tool operates in two stages: offline and online.
In the offline stage, we construct a source code vulnerability dataset and fine-tune the binary-to-source alignment model.
The online stage proceeds through four steps.
First, given a target binary file, \tool decompiles it using Ghidra~\cite{rohleder2019hands} and extracts each function as pseudo-code. 
Next, for each extracted pseudo-code, the framework retrieves the most similar vulnerabilities according to the source code vulnerability repository through the binary-to-source alignment model. 
To reduce false positives, a context-aware vulnerability filter is then applied, eliminating non-vulnerable functions based on contextual matching. Finally, \tool employs a large language model to determine whether the binary function has been patched.

\subsection{Source Code Vulnerability Dataset Construction}
In this stage, we construct a source code vulnerability dataset consisting of two components: the source code of patched and unpatched vulnerabilities, referred to as \textit{VulRepo}, and their corresponding file-level contextual code, referred to as \textit{FullRepo}.

First, we collected all CVEs from the National Vulnerability Database (NVD)~\cite{nvd} up to January 2025. 
We removed those whose status was not \textit{PUBLIC} or \textit{APPLICATION}, as such CVEs either lack publicly available details or are not directly relevant to software applications. After the filtering, we retained approximately 400K entries.
Since the NVD typically describes only the affected versions of third-party libraries (TPLs) without specifying the exact location of the vulnerable function, we identified vulnerable functions through their associated patch commits. By detecting resource hyperlinks labeled as \textit{Patch}, we collected 18K CVEs with corresponding patch commits on GitHub. 
In this study, we focus exclusively on vulnerabilities in C/C++ projects. Therefore, we filtered out CVEs unrelated to C/C++ (i.e., cases where the vulnerable function was not located in \texttt{.c}, \texttt{.cpp}, or \texttt{.h} files), resulting in 7K CVEs. 
From these, we collected approximately 14K patched and unpatched vulnerability functions in our vulnerability database. Moreover, to capture the necessary contextual information, we also collected all the functions from the same file for each vulnerability.

\subsection{Binary-to-source Embedding Alignment}
\label{sec:model}
In this stage, we aim to encode both source code and binary code into a unified vector representation, such that once the encoding model is queried with binary functions, its corresponding source code functions can be effectively retrieved in a high-dimensional vector space. 
This is a challenging task because: 
1) There is a semantic gap between source code and binary code. 
Unlike source code, binary code consists of low-level instructions, making it hard to establish a semantic mapping. 
2) There are also huge gaps between different binary representations, even for the same source code. 
Given the same source code, using different compilers (e.g., GCC and Clang) or even different compilation options (e.g., O1 and O2 optimization levels) can result in very different binary outputs. 
Therefore, the alignment model has two goals: a) reducing the gap between the source code and binary code; At the same time, 
b) reducing the gap between different binaries compiled from the same source code.

\begin{figure*}
    \centering
\includegraphics[width=0.9\textwidth]{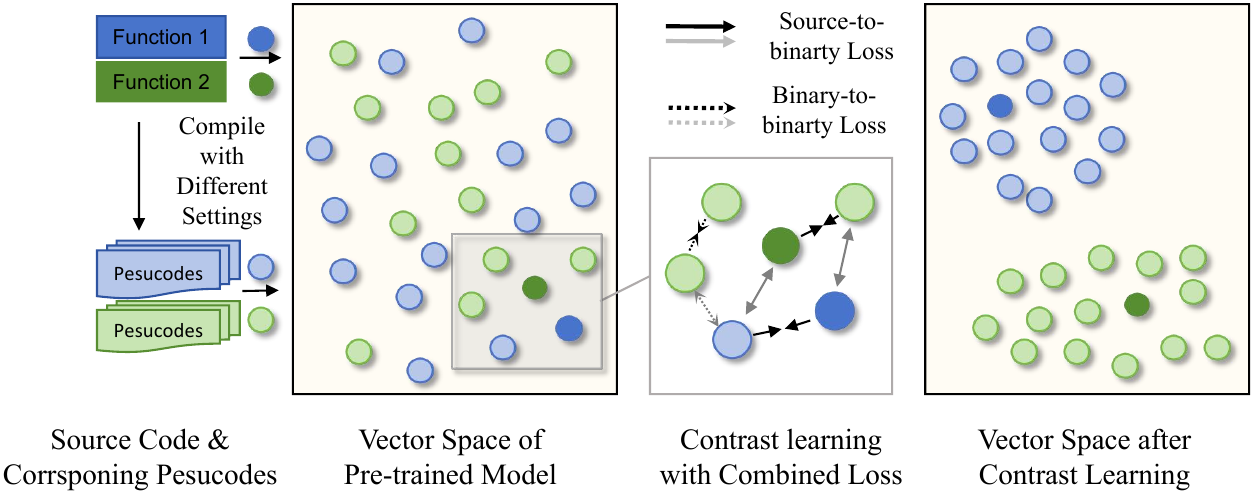}
    \caption{Contrast Learning with Combined Loss}
    \label{fig:model}
\end{figure*}

Inspired by the great success of code representations learning, which transforms source code into vector embeddings while preserving its semantic and structural information~\cite{jain2021contrastive,shi2023cocosoda}, we extend this idea to the \textit{binary-to-source} mapping task. 
Particularly, we start with a pre-trained model, ModernBert~\cite{warner2024smarter}, and train it with $\langle$\textit{binary function}, \textit{src function}$\rangle$ pairs for learning \textit{binary-to-source} mappings. 
\textbf{Ideally, a perfect shared embedding space should not only cluster the binary code close to its corresponding source code, but also close to other binaries compiled from the same source code.}
Based on this assumption, we leverage the contrastive learning technique to push semantically equivalent source and binary code pairs closer together, while pushing irrelevant pairs apart, as shown in Fig.~\ref{fig:model}.
To achieve this goal, we design a novel loss function $\mathcal{L}$ based on Circle Loss~\cite{sun2020circle} for our task.
The purpose of this loss is to minimize the distances of positive samples (semantically equivalent) and maximize the distances of negative samples (irrelevant) in the vector space. 
Since we aim to align both \textit{binary-to-source} and \textit{binary-to-binary} embeddings, $\mathcal{L}$ combines a \textit{binary-to-source} loss function $\mathcal{L}_{bs}$ and a \textit{binary-to-binary} loss function $\mathcal{L}_{bb}$.

More formally, let $C = \{c_1, c_2...c_N\}$ represent a set of source codes. 
For each source code $c_i \in C$, it has a corresponding binary set $B_i = \{b_i^1, b_i^2, ..., b_i^M\}$, where each $b_i^j$ denotes a binary compiled from $c_i$ under a specific compilation setting. 
For the \textit{binary-to-source} loss function $\mathcal{L}_{bs}$, the positive (semantically equivalent) pairs can be constructed by $(b_i^j, c_i)$, while the negative (irrelevant) pairs can be constructed by $(b_i^j, c_k)$ where $i \neq k$. 
We denote the similarity scores of the positive pair and negative pair as $\{s_p^i\}(i=1,2,..., K)$ and $\{s_n^j\}(j=1,2,..., L)$, respectively.
Then, the binary-to-source loss function $\mathcal{L}_{bs}$ can be calculated by following equation:
\[
\mathcal{L}_{bs} = \log\Big(1 + \sum_{j=1}^{L}\sum_{i=1}^{K}
\exp\big(\gamma \alpha_n^j (s_n^j - \Delta_n)
- \gamma \alpha_p^i (s_p^i - \Delta_p)\big)\Big)
\]
Here, $\alpha_{p}^{i}$ and $\alpha_{n}^{j}$ are dynamic weights used to adjust the optimization strength for positive and negative samples. 
$\Delta_{p}$ and $\Delta_{n}$ are typically set relative to the margin parameter $m$, that $\Delta_{p} + \Delta_{n} = m$. 
In this context, $\gamma$ serves as a scale factor, and $m$ represents a margin designed to enhance the separation of similar and dissimilar samples.

Similarly, the binary-to-binary loss function $\mathcal{L}_{bb}$ aims to minimize the similarity between irrelevant binaries while maximizing the similarity between binaries compiled from the same source (with different settings).
The positive pairs can be constructed by $(b_i^j, b_i^k)$, and the negative pairs can be constructed by $(b_i^j, b_k^j)$ where $i \neq k$. 
We denote the similarity scores of the positive pair and negative pair as $\{o_p^i\}(i=1,2,..., P)$ and $\{o_n^j\}(j=1,2,..., Q)$, respectively.
The binary-to-binary loss function $\mathcal{L}_{bb}$ can be calculated by following equation:
\[
\mathcal{L}_{bb} =
\log\Bigg(1 +
\sum_{j=1}^{P}\sum_{i=1}^{Q}
\exp\Big(
\gamma \alpha_n^j (o_n^j - \Delta_n)
-\gamma \alpha_p^i (o_p^i - \Delta_p)
\Big)
\Bigg)
\]
Finally, the overall loss function $\mathcal{L}$ is defined as:
\[
\mathcal{L} = \beta\mathcal{L}_{bs} + (1-\beta)\mathcal{L}_{bb}
\]
in which $\beta$ balances the weight for binary-to-source and binary-to-binary loss function.

\begin{figure*}
    \centering
    \includegraphics[width=0.9\textwidth]{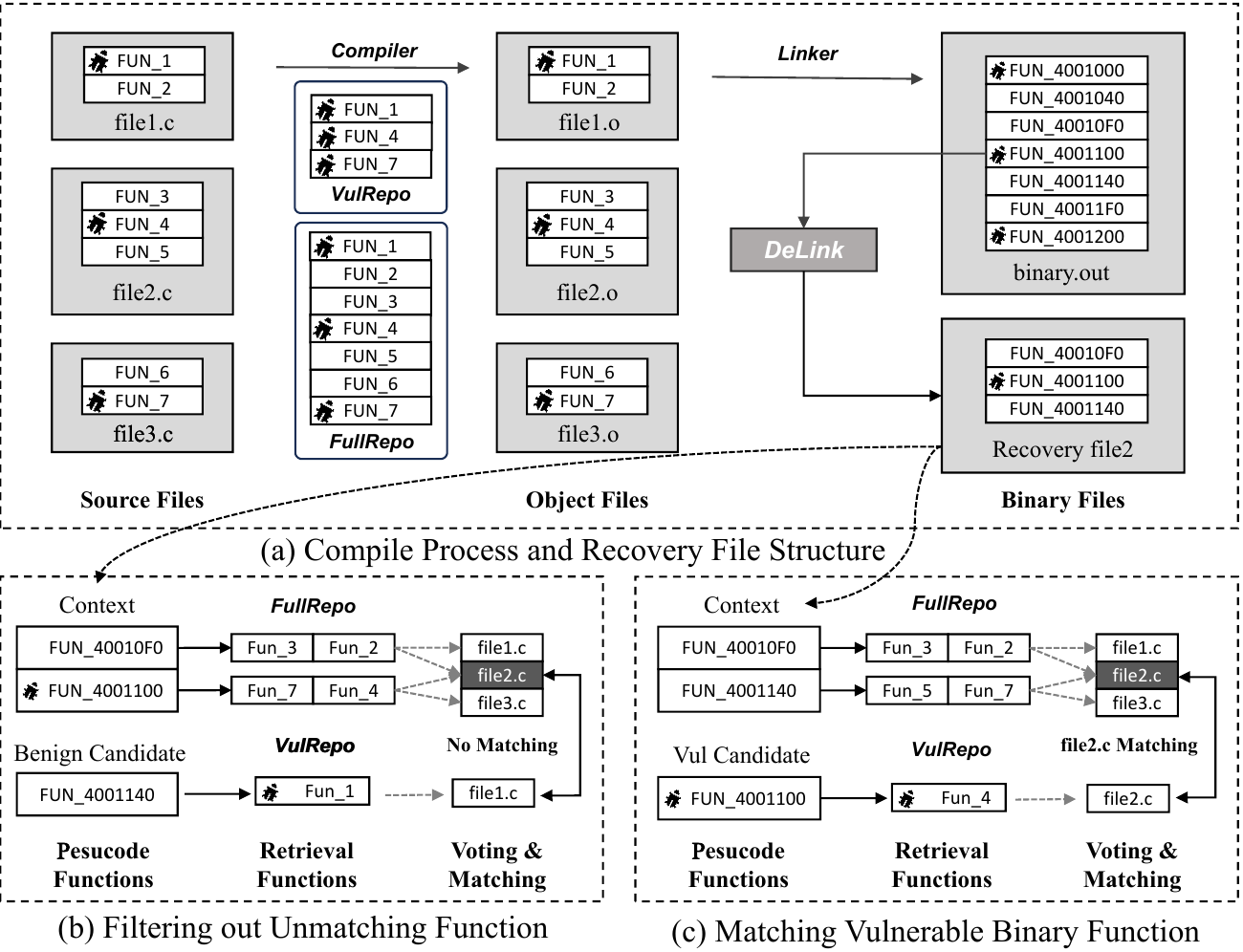}
    \caption{Example of Context-aware Vulnerability Filter}
    \label{fig:filter}
\end{figure*}
\subsection{Context-aware Vulnerability Filtering}
\label{sec:filter}
Previous studies often consider the vulnerability detection task as a classification problem, if the matching score between a binary function and a known bug exceeds a pre-defined threshold, then the binary function is considered as vulnerable. 
However, the similarity-based approach heavily relies on the selection of the threshold. 
To overcome this limitation, we propose a novel context-aware vulnerability filter to remove non-vulnerable binary functions, rather than setting respective thresholds for all CVEs' source functions. 
Our approach is inspired by the observation from prior work that: \textit{"Functions from the same source file are placed one after another continuously in the final binary program, by the compiler~\cite{karande2018bcd, lang2024delink}."}
Based on this, the filter eliminates false positives by applying a retrieval consistency criterion, which ensures that the file of a candidate function retrieved from \textit{VulRepo} matches the files of its contextual functions retrieved from \textit{FullRepo}.


We first reconstruct the file structure of the target binary $B$ using \textsc{Delink}~\cite{lang2024delink}, yielding a mapping $Files_B$ from functions to their corresponding files .
Then, each pseudocode function $f$ in $B$ is considered as a vulnerable candidate for further analysis.
To incorporate contextual information, we collect the set of context pseudocode functions $C_f$ that are located in the same file as $f$.
For each vulnerable candidate $f$ and its corresponding context pseudocode functions $C_f$, we leverage two similarity-based retrieval steps by querying the binary-to-source alignment model:
\begin{itemize}[leftmargin=*]
\item Vulnerability retrieval: The candidate pseudocode function $f$ is queried against the source code vulnerability repository $VulRepo$ using \textsc{RetrieveTopK}, which returns the Top-1 most similar source code vulnerabilities.
The corresponding source file of the retrieved function is marked as $F_v$.
\item Contextual retrieval:
Each context pseudocode function $c_i \in C_f$ is independently queried against the full context repository $FullRepo$ using \textsc{RetrieveTopK}. For every $c_i$, the retrieved Top-5 source code functions construct a set of associated files $F_c^i$. These sets across all context pseudocode functions produce a two-dimensional structure $F_c = \{F_c^1, F_c^2, \dots\}$, which captures candidate file predictions from the perspective of each context pseudocode function.
\end{itemize}

To determine the most likely source file $\hat{F}_c$ of the context pseudocode function $C_f$, we aggregate the contextual file predictions $F_c$ by majority voting.
Specifically, for each file $F'$ we count its frequency of occurrence across $F_c^1,\dots, F_c^m$ and select the file with the highest count as the most likely source file $\hat{F}_c$ .
Finally, if the predicted context file $\hat{f}_c$ belongs to the set $F_v$, it means that the file retrieved from the vulnerability repository and the file inferred from the candidate’s context correspond to the same source file. In this case, the retrieved vulnerability is considered valid, and the candidate pseudocode function $f$ is flagged as vulnerable.
Conversely, if $\hat{F}_c \notin F_v$, it means that the file of retrieved function from the vulnerability repository and the file inferred from the surrounding context of the candidate function $f$ correspond to different source files. In other words, the retrieved vulnerability reference cannot be consistently validated by the local context, suggesting that the retrieval is unreliable. Therefore, the candidate is treated as benign and discarded to avoid false positives.
\begin{table*}[htbp]
\caption{The example prompt for CVE-2018-14470}
\small
\centering
\begin{tabular}{p{3cm}|m{6.5cm}|m{6.5cm}}
\hline
\toprule
Prompt Type & \multicolumn{2}{c}{Instantiation} \\
\bottomrule
\toprule
Role Designation & \multicolumn{2}{m{13cm}}{
\textit{You are an expert in cybersecurity and reverse engineering, specializing in identifying vulnerabilities (CVEs) and patches in binary pseudocode.}}\\
\hline
Task & \multicolumn{2}{m{13cm}}{
\textit{You will be provided with pseudocode, the relevant CVE, examples of patched and unpatched cases, and the corresponding code diff. Determine whether the provided pseudocode is patched or not.}}\\
\hline
CVE description & \multicolumn{2}{m{13cm}}{
\textbf{CVE-2018-14470: }
The Babel parser in tcpdump before 4.9.3 has a buffer over-read in print-babel.c:babel\_print\_v2().}\\
\hline
\multirow{8}{*}{Code example}&\makecell[c]{Patched Code Example}&\makecell[c]{Unpatched Code Example}\\
&
  \begingroup\fvset{fontsize=\scriptsize, breaklines, numbersep=2pt, breakanywhere}\input{minted-cache/approach-original.tex}\endgroup
&
  \begingroup\fvset{fontsize=\scriptsize, breaklines, numbersep=2pt, breakanywhere}\input{minted-cache/approach-variant.tex}\endgroup
\\
\hline
\multirow{1}{*}[4ex]{Code Diff}&
\multicolumn{2}{c}{
\includegraphics[]{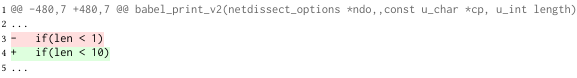}}
\\
\hline
\multirow{5}{*}{\makecell[c]{Chain-of-thought \\ Reasoning}} 
& \multicolumn{2}{m{13cm}}{\textbf{1. Understand the CVE:} Analyze the vulnerability and impacted behavior.}\\
& \multicolumn{2}{m{13cm}}{\textbf{2. Analyze Patched/Unpatched Source Code:} Compare patched/unpatched case to identify the key logical or behavioral changes that address the CVE.}\\
& \multicolumn{2}{m{13cm}}{\textbf{3. Check the Binary Function Pseudocode:} Determine if the pseudocode incorporates the necessary changes to mitigate the CVE.}\\
\hline

\bottomrule
\end{tabular}
\label{tab: prompt}
\end{table*}

Fig.~\ref{fig:filter} presents two examples of how the context-aware vulnerability filter eliminates benign candidates and identifies vulnerable candidates. 
We demonstrate the process of building \textit{VulRepo} and \textit{FullRepo} regarding three source files as an example. 
Then the DeLink tool can recover the source file structure for each pseudocode function within the binary output.

Following that, our filter works as follows: First, as shown in Fig.~\ref{fig:filter}(b), given a candidate pseudocode function \texttt{FUN\_4001140} (which is benign), we query \textit{VulRepo} and retrieve \texttt{FUN\_1} in \textit{file1.c}, suggesting that the candidate pseudocode function is likely derived from either \textit{file1.c}.
Then, based on the result of \textsc{Delink}, we identified two context pseudocode functions related to the target candidate, namely \texttt{FUN\_40010F0} and \texttt{FUN\_4001100}.
Similarly, when querying each contextual pseudocode function against \textit{FullRepo}, \texttt{FUN\_2} in \textit{file1.c} and \texttt{FUN\_3} in \textit{file2.c} are retrieved for \texttt{FUN\_40010F0}, while \texttt{FUN\_6} in \textit{file3.c} and \texttt{FUN\_4} in \textit{file2.c} are retrieved for \texttt{FUN\_4001100}.
Finally, since \textit{file2.c} appears most frequently, it is voted as the most likely source file, indicating that these contextual pseudocode functions are most probably from \textit{file2.c}.
However, the source file of the candidate pseudocode function \texttt{FUN\_4001140} (i.e., \textit{file1.c}) does not match the source file of its contextual pseudocode functions (i.e., \textit{file2.c}).
Therefore, we conclude that the vulnerability retrieved for the candidate pseudocode function \texttt{FUN\_4001140} in \textit{VulRepo} is incorrect, and we accordingly annotate this candidate pseudocode function as benign.

In contrast, if the pseudocode function candidate is vulnerable, as shown in Fig.~\ref{fig:filter}(c), given \texttt{FUN\_4001100} as the candidate pseudocode function (which is vulnerable), the retrieved results (i.e., \texttt{FUN\_4}) suggest that the pseudocode function is likely from \textit{file2.c}, and its context pseudocode functions are most likely from \textit{file2.c}.
Since the candidate pseudocode function and its context pseudocode functions are consistently associated with the same source file (\textit{file2.c}), we annotate \texttt{FUN\_4001100} as a vulnerable pseudocode function that is compiled from the vulnerability \texttt{FUN\_4}.

In summary, we filter out false positive cases not by relying on a strict pre-defined threshold, but by combining a loose similarity threshold with context-based validation. The low threshold serves as a coarse filter to remove clearly irrelevant matches, while the context-aware voting mechanism enforces stricter consistency, thereby reducing false positives more effectively.

\subsection{LLM-based Vulnerability Validation}
\label{sec:agent}
In the previous stage, we identified vulnerable binary function candidates from a given binary file, linking each function to its corresponding CVE (e.g., Top-1 CVE in this study). 
Each CVE includes a patched and unpatched src function version. 
However, our context-aware vulnerability filter only eliminates false positives where contextual inconsistencies are detected. 
As the patched and unpatched vulnerabilities share the same contexts, the filter is unable to further recognize these cases. 
As a result, the filtered vulnerable binary functions can be patched versions (false positives), where the vulnerability has already been fixed.  
Our \textit{binary-to-source} alignment model can effectively retrieve semantically relevant CVEs, but it has difficulty in distinguishing two similar codes, especially when the code patch slightly changes the original code. 
Therefore, in practice, an already patched binary function can be wrongly matched to its original CVE, highlighting the need to further validate whether the vulnerability is patched or not. 


Identifying whether a binary function is patched or not is a non-trivial task. 
Inspired by the powerful capability of large language models (LLMs) in binary code understanding~\cite{tan2024llm4decompile,she2024wadec}, we designed an LLM-based agent to further validate each vulnerable binary function candidate. 
Specifically, for a given binary function, we collect the patched version and unpatched version source code of its corresponding CVE. 
We further obtain the code diff by comparing the patched and unpatched versions via Git diff. 
Then, we design the LLM-based agent as follows: 

(1) Role Designation: we assign the agent ``\textit{an expert role in cybersecurity security and reverse engineering}'', eliciting its necessary knowledge on binary code understanding. 

(2) Task definition: we define the agent's task as ``\textit{Determining whether the provided pseudocode is patched or not based on the relevant CVE, utilizing examples of patched and unpatched source code and their corresponding code diffs.}''. This enables the agent to capture the vulnerability-specific patch characteristics and assess whether the corresponding fixes are reflected in the target pseudocode.

(3) Chain-of-thought reasoning: To enhance the agent's decision-making, we design the chain-of-thought reasoning steps for this agent as follows: ``Perform this task by following the steps: Step 1. Understand the CVE: Analyze the CVE and comprehend its impact on source code; Step2: Analyze the patched/unpatched source code samples: compare differences between patched and unpatched cases, and identify the key logic or behavioral changes that addresses the CVE; Step3: Check the binary function's pseudocode: Based on the analysis of source code, determine if the pseudocode incorporates necessary changes to mitigate the CVE.'' 
The LLM-based agent checks each vulnerable function candidate to validate if it is patched or not, if the vulnerable binary function is patched, then it is regarded as a false positive, otherwise it is validated as a real vulnerable binary function.

\subsection{Implementation}
\label{sec:imp}
In this study, we use a popular tool, Ghidra~\cite{rohleder2019hands}, to decompile the target binary file.
For the binary-to-source alignment model, we adopt \textit{ModernBERT}~\cite{warner2024smarter} as our base model, which is a popular encoder-only embedding model, offering a great performance-size trade-off for retrieval tasks.
Following the default configuration of circle loss, we set the hyperparameters as $\gamma = 256$ and $m = 0.25$. 
To ensure that the distance between binary and source code is greater than that between binaries, we set $\beta = 0.8$. 
We fine-tune the model using 8 $\times$ A100 GPUs, with the fine-tuning process adhering to the following hyperparameters: a learning rate of $3e^{-5}$, a batch size of 1024, and the training epochs of 10 epochs. 
We employ the LLM validator based on the GPT-6 model, which demonstrates strong capabilities in code intelligence and provides fast response speeds.

%% file: minted-cache/approach-original.tex
\begin{MintedVerbatim}[commandchars=\\\{\}]
\PYG{k}{static}\PYG{+w}{ }\PYG{k+kt}{void}\PYG{+w}{ }\PYG{n+nf}{babel\PYGZus{}print\PYGZus{}v2}\PYG{p}{(}\PYG{n}{netdissect\PYGZus{}options}\PYG{+w}{ }\PYG{o}{*}\PYG{n}{ndo}\PYG{p}{,}\PYG{k}{const}\PYG{+w}{ }\PYG{n}{u\PYGZus{}char}\PYG{+w}{ }\PYG{o}{*}\PYG{n}{cp}\PYG{p}{,}\PYG{+w}{ }\PYG{n}{u\PYGZus{}int}\PYG{+w}{ }\PYG{n}{length}\PYG{p}{)}
\PYG{p}{\PYGZob{}}
\PYG{+w}{    }\PYG{k}{case}\PYG{+w}{ }\PYG{n+no}{MESSAGE\PYGZus{}UPDATE}\PYG{p}{:}\PYG{+w}{ }\PYG{p}{\PYGZob{}}
\PYG{+w}{        }\PYG{k}{if}\PYG{+w}{ }\PYG{p}{(}\PYG{o}{!}\PYG{n}{ndo}\PYG{o}{\PYGZhy{}\PYGZgt{}}\PYG{n}{ndo\PYGZus{}vflag}\PYG{p}{)}\PYG{+w}{ }\PYG{p}{\PYGZob{}}
\PYG{+w}{            }\PYG{n}{ND\PYGZus{}PRINT}\PYG{p}{((}\PYG{n}{ndo}\PYG{p}{,}\PYG{+w}{ }\PYG{l+s}{\PYGZdq{} update\PYGZdq{}}\PYG{p}{));}
\PYG{+w}{            }\PYG{k}{if}\PYG{p}{(}\PYG{n}{len}\PYG{+w}{ }\PYG{o}{\PYGZlt{}}\PYG{+w}{ }\PYG{l+m+mi}{10}\PYG{p}{)}
\PYG{+w}{                }\PYG{n}{ND\PYGZus{}PRINT}\PYG{p}{((}\PYG{n}{ndo}\PYG{p}{,}\PYG{+w}{ }\PYG{l+s}{\PYGZdq{}/truncated\PYGZdq{}}\PYG{p}{));}
\PYG{+w}{            }\PYG{k}{else}
\PYG{+w}{                }\PYG{n}{ND\PYGZus{}PRINT}\PYG{p}{((}\PYG{n}{ndo}\PYG{p}{,}\PYG{+w}{ }\PYG{l+s}{\PYGZdq{}\PYGZpc{}s\PYGZpc{}s\PYGZpc{}s\PYGZdq{}}\PYG{p}{,}
\PYG{p}{\PYGZcb{}}
\end{MintedVerbatim}

%% file: minted-cache/approach-variant.tex
\begin{MintedVerbatim}[commandchars=\\\{\}]
\PYG{k}{static}\PYG{+w}{ }\PYG{k+kt}{void}\PYG{+w}{ }\PYG{n+nf}{babel\PYGZus{}print\PYGZus{}v2}\PYG{p}{(}\PYG{n}{netdissect\PYGZus{}options}\PYG{+w}{ }\PYG{o}{*}\PYG{n}{ndo}\PYG{p}{,}\PYG{k}{const}\PYG{+w}{ }\PYG{n}{u\PYGZus{}char}\PYG{+w}{ }\PYG{o}{*}\PYG{n}{cp}\PYG{p}{,}\PYG{+w}{ }\PYG{n}{u\PYGZus{}int}\PYG{+w}{ }\PYG{n}{length}\PYG{p}{)}
\PYG{p}{\PYGZob{}}
\PYG{+w}{    }\PYG{k}{case}\PYG{+w}{ }\PYG{n+no}{MESSAGE\PYGZus{}UPDATE}\PYG{p}{:}\PYG{+w}{ }\PYG{p}{\PYGZob{}}
\PYG{+w}{        }\PYG{k}{if}\PYG{+w}{ }\PYG{p}{(}\PYG{o}{!}\PYG{n}{ndo}\PYG{o}{\PYGZhy{}\PYGZgt{}}\PYG{n}{ndo\PYGZus{}vflag}\PYG{p}{)}\PYG{+w}{ }\PYG{p}{\PYGZob{}}
\PYG{+w}{            }\PYG{n}{ND\PYGZus{}PRINT}\PYG{p}{((}\PYG{n}{ndo}\PYG{p}{,}\PYG{+w}{ }\PYG{l+s}{\PYGZdq{} update\PYGZdq{}}\PYG{p}{));}
\PYG{+w}{            }\PYG{k}{if}\PYG{p}{(}\PYG{n}{len}\PYG{+w}{ }\PYG{o}{\PYGZlt{}}\PYG{+w}{ }\PYG{l+m+mi}{1}\PYG{p}{)}
\PYG{+w}{                }\PYG{n}{ND\PYGZus{}PRINT}\PYG{p}{((}\PYG{n}{ndo}\PYG{p}{,}\PYG{+w}{ }\PYG{l+s}{\PYGZdq{}/truncated\PYGZdq{}}\PYG{p}{));}
\PYG{+w}{            }\PYG{k}{else}
\PYG{+w}{                }\PYG{n}{ND\PYGZus{}PRINT}\PYG{p}{((}\PYG{n}{ndo}\PYG{p}{,}\PYG{+w}{ }\PYG{l+s}{\PYGZdq{}\PYGZpc{}s\PYGZpc{}s\PYGZpc{}s\PYGZdq{}}\PYG{p}{,}
\PYG{p}{\PYGZcb{}}
\end{MintedVerbatim}

%% file: sections/4-evaluation.tex
\section{Evaluation}
In this section, we attempt to investigate the performance of \tool by answering the following research questions:
\begin{itemize}[leftmargin=*]
    \item \textbf{RQ1:} How effective is \tool in detecting CVEs at the binary-file level?
    \item \textbf{RQ2:} How effective is \tool in retrieving and localizing fine-grained, function-level vulnerabilities from binaries?
    \item \textbf{RQ3:} How effective is the combined loss in aligning binary and source code?
    \item \textbf{RQ4:} How does each component of \tool contribute to its overall performance?
\end{itemize}

\subsection{Dataset}
In this study, we need a \textit{binary-to-source} matching dataset for training and a binary vulnerability dataset for evaluation. 
\begin{itemize}[leftmargin=*]
\item \textbf{Binary-to-source Matching Tranining Dataset.} 
To train our alignment model, we need a dataset that consists of $\langle$binary function, src function$\rangle$ pairs. 
We reused the dataset from \texttt{BinaryAI}~\cite{jiang2024binaryai}, which is collected from package management platforms such as Arch Linux Packages\cite{Arch_linux} and the Arch User Repository (AUR)~\cite{Arch_User_Repository}. 
The dataset consists of source code and its corresponding binary function pairs in terms of different compilation settings. 
We split the dataset into training, validation, and testing sets using an 8:1:1 ratio. 
We extract positive and negative samples from our training set to facilitate contrastive learning. 
As a result, our training dataset consists of 10M binary-to-source pairs and binary-to-binary pairs. 

\item \textbf{Evaluation Dataset.}
In this study, we aim to evaluate binary vulnerability detection. 
We employ two widely used datasets, i.e., BinXray~\cite{xu2020patch} and PS3~\cite{zhan2024ps3}, for our evaluation. 
The BinXray dataset contains 187 binary files and 479 CVEs, which are compiled from 12 popular projects using GCC in default setting (O2). 
The PS3 dataset contains 846 binary files and 62 CVEs, compiled from 4 projects using two different compilers (GCC, Clang) and four different optimization levels (O0, O1, O2, O3). 
We strip all the binary files to remove the debugging information of them. 
Unlike \textit{binary-to-binary} vulnerability detection, which uses the compiled binary code as references. 
These evaluation datasets are formatted as $\langle$binary file, CVE List$\rangle$ pairs, where the CVE List includes a list of CVEs associated with this binary file. 
Each CVE is linked to a specific binary function. 

\end{itemize}

\subsection{Baseline}
We evaluate \tool against a set of baselines, which includes \textit{binary-to-source} matching-based baselines, and SCA-based baselines. 
We introduce baseline details as follows: 

\begin{itemize}[leftmargin=*]
\item \textbf{B2SFinder}~\cite{yuan2019b2sfinder}. B2SFinder is a \textit{binary-to-source} matching tool to detect the reuse of open-source software components within the commercial off-the-shelf (COTS) software. 
B2SFinder incorporates 7 shared features and a weighted feature matching algorithm to calculate a matching score between binary code and source code. 
    
\item \textbf{CodeCMR}~\cite{yu2020codecmr}. 
CodeCMR is an end-to-end neural network designed for function level \textit{binary-to-source} code matching. 
It adopts DPCNN model for source code feature extraction and GNN model for binary code extraction. 
    
\item \textbf{CVE-BIN-Tool}~\cite{cve-bin-tool}. 
CVE-BIN-Tool is an open-source tool developed by Intel to help developers find known vulnerabilities in binaries through software composition analysis.
    
\item \textbf{BinaryAI}~\cite{jiang2024binaryai}. 
BinaryAI is a state-of-the-art \textit{binary-to-source} SCA commercial tool, which achieved promising performance on binary source code matching and TPL detection. 
\end{itemize}

For the above baselines, we utilize their original implementations and default threshold settings in theirs papers and usage guidelines. 
To ensure a fair comparison, we adopt the same training set for CodeCMR. 
For binary-to-source matching models (i.e., B2SFinder and CodeCMR), vulnerabilities are identified based on the results retrieved from the vulnerability repository. 
For SCA-based approaches (i.e., CVE-BIN-TOOL and BinaryAI), vulnerabilities are determined by examining the identified TPL and the associated impact information from the NVD.

\subsection{RQ1: Effectiveness of Vulnerability Detection in Binary File}
In this RQ, we evaluate our \tool and the aforementioned baselines on binary-file level vulnerability detection. 
Specifically, given a complete binary file, we examine how effective the model is in detecting whether the file contains known vulnerabilities (CVEs). 
We use Precision (P), Recall (R), and F1 score as evaluation metrics for this detection task.
The evaluation result is illustrated in Table~\ref{tab:rq1}. We can see that \textbf{our \tool outperforms all baselines by a large margin in terms of all evaluation metrics}.
Compared to the SOTA tool, i.e., BinaryAI, our tool demonstrates a 21.7\% improvement in Precision, a 1.3\% increase in Recall, and an 11.3\% enhancement in F1 score on the BinXray dataset. 
Furthermore, it surpasses BinaryAI by 25.0\%, 9.5\%, and 18.0\% in Precision, Recall, and F1 score, respectively, on the PS3 dataset.
The experimental results show the advantage of \tool in detecting the binary vulnerability.
The highest performance of Precision (i.e, 0.84 and 0.75 on both datasets) indicates the effectiveness of the context-aware vulnerability filter and LLM-based judge in eliminating the false positives. 

\begin{table}
\centering
\caption{Result of Vulnerability Detection }
\label{tab:rq1}
\begin{tabular}{c|ccc|ccc}
\toprule
\multirow{2}{*}{Approach} & \multicolumn{3}{c}{BinXray} & \multicolumn{3}{c}{PS3}\\
\cline{2-7}
& P & R & F1 & P & R & F1\\
\hline
B2SFinder & 0.02 & 0.03 & 0.02 & 0.02 & 0.02 & 0.02 \\
CodeCMR & 0.23 & 0.16 & 0.19 & 0.13 & 0.09 & 0.11\\
CVE-BIN-TOOL & 0.32 & 0.34 & 0.33& 0.27 & 0.27 & 0.27\\
BinaryAI & 0.69 & 0.73 & 0.71 & 0.60&0.63 & 0.61\\

\tool & \textbf{0.84} & \textbf{0.74} & \textbf{0.79}&\textbf{0.75} &\textbf{0.69 }& \textbf{0.72}  \\
\bottomrule
\end{tabular}
\end{table}

\begin{table*}
\centering
\caption{Result of Vulnerability Detection in Different Compilation Settings (Precision/Recall/F1)}
\label{tab:rq1_ps3}
\begin{tabular}{c c|cccc}
\toprule
Compiler & Approach & O0 & O1 & O2 & O3 \\
\midrule
\multirow{2}{*}{GCC} 
& BinaryAI 
& 0.65/0.68/0.66 & 0.59/0.62/0.61 & 0.69/0.71/0.70 & 0.54/0.57/0.55 \\
& \tool 
& 0.77/0.71/0.74 & 0.72/0.68/0.70 & 0.81/0.73/0.78 & 0.72/0.65/0.68 \\
\midrule
\multirow{2}{*}{Clang} 
& BinaryAI 
& 0.64/0.67/0.65 & 0.58/0.58/0.58 & 0.66/0.70/0.68 & 0.47/0.51/0.49 \\
& \tool 
& 0.77/0.71/0.74 & 0.72/0.68/0.70 & 0.80/0.73/0.76 & 0.69/0.63/0.66 \\
\bottomrule
\end{tabular}
\end{table*}

By comparing the performance of \tool and baseline on the two datasets, we observed a performance decline across \tool and the learning-based baseline (BinaryAI, CodeCMR) on the PS3 dataset. 
We attribute this decrease to the varied compilation settings in the PS3 dataset. 
It is important to emphasize that \textbf{\tool is more robust than baselines on the PS3 dataset}, with reductions of 10.7\%, 6.7\%, and 8.8\% in Precision, Recall, and F1 score, respectively. 
In contrast, both CodeCMR and BinaryAI exhibited a significantly larger performance drop. 
We attribute the robustness of \tool to our alignment embedding model design, which combines loss from \textit{binary-to-source} as well as loss from \textit{binary-to-binary} alignment. 
We found that both B2SFinder and CVE-BIN-TOOL were less affected on PS3 dataset by the compilation settings, as they rely heavily on the ASCII string literals in the binary, which are less influenced by compilation configurations.

We further analyze the performance of \tool on the PS3 dataset to investigate the impact of different compilation settings, as shown in Table~\ref{tab:rq1_ps3}. 
Our findings indicate that \tool consistently outperforms BinaryAI across all compilation settings. 
Specifically, \tool achieves the highest improvement under the O3 optimization level using Clang, with increases of 46.8\%, 23.5\%, and 34.7\% in Precision, Recall, and F1 score, respectively.
The result confirms the robustness of \tool.

By comparing performance across different optimization levels, we found that O2 and O1 achieve higher F1 scores, while O3 performs worse. There are two key reasons for this trend.
This is expected because aggressive optimizations in \texttt{O3}, such as inlining, loop unrolling, and dead-code elimination, substantially alter function structures, making binary-to-soce matching more challenging. We also observe performance differences across GCC and Clang, highlighting the impact of compiler-specific code generation on vulnerability detection.


\subsection{RQ2: Effectiveness of Retrieving Vulnerabilities for Binary Function}
\label{sec:RQ2}
In addition to detecting vulnerabilities at the binary-file level, our approach also supports finer-grained analysis at the binary-function level. 
Beyond merely identifying the presence of vulnerabilities, \tool can retrieve and report the corresponding source functions. 
For a given vulnerable binary function, if \tool successfully retrieves its corresponding source function within the Top-K results, we count it as a successful retrieval. 
In this RQ, we evaluate \tool against binary-to-source matching baselines (B2SFinder and CodeCMR), which are capable of retrieving the corresponding vulnerable source functions given a binary function. 
We exclude BinaryAI from this comparison since it is limited to coarse-grained project-level detection and cannot localize the specific vulnerable function within a binary. 

\begin{figure}
    \centering
    \includegraphics[width=0.4\textwidth]{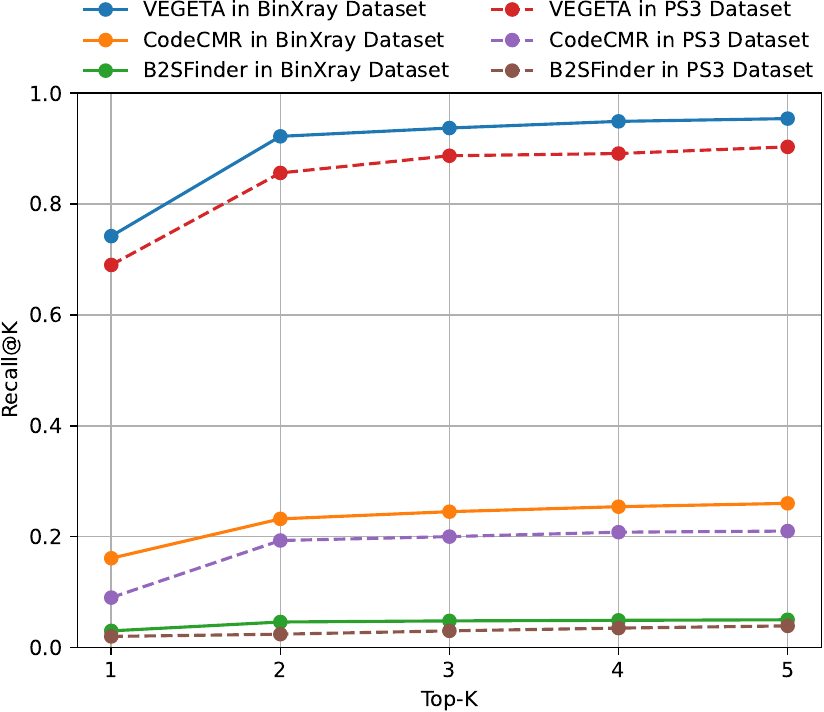}
    \caption{The Result of Function-level Vulnerability Detection}
    \label{fig:rq2}
\end{figure}

According to figure~\ref{fig:rq2}, we found that \textbf{our \tool significantly outperforms two baseline methods in retrieving source code vulnerability cases across both datasets}. 
The Recall@5 exceeding 0.9 on both datasets indicates that our \tool can effectively assist developers in locating and verifying vulnerabilities within just a few attempts.
Notably, the performance of both \tool and CodeCMR shows a significant increase when comparing Recall@1 to Recall@2. 
We attribute this to the challenge that embedding models face in detecting patches within pseudo code. 
Since each vulnerability in our repository includes both patched and unpatched versions, the high Recall@2 indicates that \tool can accurately identify the type of vulnerability. 
However, since pseudo code is more abstract and lacks concrete syntax and data structure, it remains a challenge for LLMs to precisely identify patches within pseudo code by comparing them with source code diff. 

\subsection{RQ3: Effectiveness of Combined Loss}

We evaluate the effectiveness of the proposed combined loss in aligning the embeddings of binaries and source code.
We compare our Combined Loss against the original Circle Loss and the CLIP loss adopted in BinaryAI.
To ensure fairness, we apply each loss function to both ModernBERT (the base model used in this work) and Pythia (the base model employed in BinaryAI), thereby isolating the effect of the loss functions from that of the underlying model architectures.

As shown in Table~\ref{tab:rq3_1}, the impressive performance of the binary-to-source alignment model can be attributed to both the model architecture and the loss function. First, we observe that our combined loss demonstrates strong generalizability across different base models, achieving the best retrieval performance in both cases. Specifically, on Pythia, the combined loss improves MRR, Recall@1, Recall@5, and Recall@10 by 15.7\%, 27.3\%, 18.2\%, and 12.7\%, respectively, compared with the original Circle Loss. Similarly, on ModernBERT, it improves by 13.9\%, 19.0\%, 11.1\%, and 5.6\% in MRR, Recall@1, Recall@5, and Recall@10, respectively. These substantial improvements highlight the effectiveness of the combined loss, which incorporates the \textit{binary-to-binary} loss to better align different binary functions compiled from the same source code under varying compilation configurations.
Moreover, we observe that consistent performance improves from using Circle Loss. On Pythia, replacing CLIP with Circle Loss increases MRR from 0.48 to 0.51 and Recall@1 from 0.28 to 0.33. On ModernBERT, the switch raises MRR from 0.67 to 0.72 and Recall@1 from 0.51 to 0.58, demonstrating the advantage of Circle Loss in emphasizing hard positive and negative examples.

\begin{table}
\centering
\small
\caption{Result of retrieving similar source function}
\label{tab:rq3_1}
\begin{tabular}{cl|ccc}
\toprule
Model & Loss Function & MRR & Recall@1  & Recall@10\\
\midrule
\multirow{3}{*}{Pythia}
& CLIP          & 0.48 & 0.28 &  0.68\\
& Circle Loss   & 0.51 & 0.33 & 0.71\\
& Combined Loss & 0.59 & 0.42 &  0.80\\
\midrule
\multirow{3}{*}{ModernBert}
& CLIP          & 0.67 & 0.51 &  0.83\\
& Circle Loss   & 0.72 & 0.58 &  0.90\\
& Combined Loss & 0.82 & 0.69 &  0.95\\
\bottomrule
\end{tabular}
\end{table}

\subsection{RQ4: Performance of Components in \tool}
\label{sec:RQ3}
In this RQ, we evaluate the contribution of each key component of \tool to the overall performance, and then examine whether these components effectively address the challenges in binary vulnerability detection.

The results of the ablation study are presented in Table~\ref{tab:rq3}. 
We found that: \textbf{All components of \tool play a crucial role, as removing any of them results in a performance decline}. 
For example, the combined circle loss function helps the embedding model effectively address cross-compilation challenges, leading to an 8.2\% and 10.8\% improvement in F1-score on the BinXray and PS3 datasets, respectively. 
The context-aware vulnerability filter overcomes the challenge of setting appropriate thresholds for different vulnerability types, effectively reducing false positives and significantly improving Precision by 13.5\% on the BinXray dataset and 15.4\% on the PS3 dataset. 
Finally, the LLM-based judge further differentiates embedding-similar vulnerabilities, reducing false positives caused by incorrectly patched vulnerability cases.

\begin{table}
\centering
\caption{Result of Ablation Study }
\label{tab:rq3}
\begin{tabular}{l|ccc|ccc}
\toprule
\multirow{2}{*}{Approach} & \multicolumn{3}{c}{BinXray} & \multicolumn{3}{c}{PS3}\\
\cline{2-7}
& P & R & F1 & P & R & F1\\
\hline
\tool - CL & 0.77 & 0.69 & 0.73 & 0.68 & 0.62 & 0.65 \\
\tool - filter & 0.74 & 0.75 & 0.74 & 0.65 & 0.71 & 0.68\\
\tool - judge & 0.81 & 0.70 & 0.76& 0.74 & 0.65 & 0.69\\
\tool & 0.84 & 0.74 & 0.79 &0.75 &0.69 & 0.72  \\
\bottomrule
\end{tabular}
\end{table}

%% file: sections/5-case_study.tex
\section{Practical Case Study}
\label{sec:case}
We evaluate the practicability and scalability of \tool through a case study and compare it with CodeCMR and BinaryAI. 
Specfically, we conduct the case study focusing on two recently disclosed CVEs (CVE-2024-51741 and CVE-2024-46981). 
These two vulnerabilities expose Redis servers to critical security risks, including denial-of-service (DoS) attacks and remote code execution (RCE). 
Our experimental setup involves three widely-used open-source libraries (\texttt{valkey}, \texttt{redis}, and \texttt{azurelinux}), which were already confirmed to be impacted by these two CVEs.
For each library, we select an older version affected by CVEs and a more recent version in which these CVEs are patched.
Both versions are compiled by GCC with the default optimization settings and stripped after compilation.

To detect the two newly identified CVEs, we updated our source code vulnerability repository by simply copying and pasting the patched and unpatched code of vulnerabilities within one minute. 
However, if we employ a binary-to-binary approach for detecting these two vulnerabilities, we must manually compile both the patched and unpatched versions of \texttt{redis} and then decompile the binary file to locate the target binary function. 
The updating process required skills from security experts, and this scaling-up process takes over an hour for each vulnerability. 

Table~\ref{tab:case} illustrates the result of the case study.
We found that CodeCMR successfully detected CVE-2024-46981 but failed to identify CVE-2024-51741 across all versions of the three libraries.
However, as shown in Fig.~\ref{fig:case}, the patch for CVE-2024-46981 consists of only a single additional line of code, making it challenging for CodeCMR to differentiate between the patched and unpatched versions of the vulnerability, resulting in false positive reports.

BinaryAI successfully identified the version of \texttt{redis} from both itself and \texttt{azurelinux} and accurately reported the corresponding vulnerabilities. 
However, since the difference between the patched and unpatched versions of \texttt{redis} involves only two functions, BinaryAI failed to identify the unpatched version and incorrectly reported the patched code as vulnerabilities.
For \texttt{valkey}, an open-source alternative to \texttt{redis} with approximately 20k stars on GitHub, BinaryAI successfully detected the version of it but failed to report the vulnerabilities.
We attribute the failure to the limited scope of the NVD, which does not include information on the affected versions of \texttt{valkey}.

In contrast, our \tool surpasses both baseline methods by detecting all vulnerabilities while avoiding false positives,indicating the practical peformance of our tool.

\begin{table}
\centering
\caption{The Result of Case Study}
\label{tab:case}
\begin{tabular}{ccccc}
  \toprule
  Library & Version & CodeCMR & BinaryAI & \tool \\
  \bottomrule
  \multirow{2}{*}{redis} & 7.4.1 & \Circle \CIRCLE & \CIRCLE \CIRCLE & \CIRCLE \CIRCLE \\ 
   & 7.4.2 & \Circle \LEFTcircle & \LEFTcircle \LEFTcircle & \CIRCLE \CIRCLE\\
   \hline
  \multirow{2}{*}{valkey} & 7.2.7 & \Circle \CIRCLE & \Circle \Circle & \CIRCLE \CIRCLE \\ 
   & 7.2.8 & \Circle \LEFTcircle & \Circle \Circle & \CIRCLE \CIRCLE \\ 
   \hline
  \multirow{2}{*}{azurelinux} & 20241230 & \Circle \CIRCLE & \CIRCLE \CIRCLE & \CIRCLE \CIRCLE \\ 
   & 20250207 & \Circle \LEFTcircle & \LEFTcircle \LEFTcircle & \CIRCLE \CIRCLE\\ 
   \bottomrule
\end{tabular}
\begin{tablenotes}
\footnotesize
\item \Circle: Missing Vulnerability
\CIRCLE: Correct Vulnerability
\LEFTcircle: Correct Vulnerability, Wrong Patch Status.
\end{tablenotes}
\end{table}

\newsavebox{\patchsourcebox}
\begin{lrbox}{\patchsourcebox}
\begin{minipage}{\columnwidth}
\centering
  \begingroup\fvset{frame=single, fontsize=\scriptsize, breaklines, numbers=left, numbersep=2pt, breakanywhere, 
highlightcolor=green!20,
    highlightlines={7}}\input{minted-cache/case-source.tex}\endgroup
\end{minipage}
\end{lrbox}
\newsavebox{\patchpseudobox}
\begin{lrbox}{\patchpseudobox}
\begin{minipage}{\columnwidth}
\centering
  \begingroup\fvset{frame=single, fontsize=\scriptsize, breaklines, numbers=left, numbersep=2pt, breakanywhere,highlightcolor=green!20,
    highlightlines={4}}\input{minted-cache/case-binary.tex}\endgroup
\end{minipage}
\end{lrbox}

\begin{figure}
\subfloat[Source Code of the Patch]{\usebox{\patchsourcebox}}

\subfloat[Pesucode of the Patch]{\usebox{\patchpseudobox}}
\caption{Case study of CVE-2024-46981}
\label{fig:case}
\end{figure}

%% file: minted-cache/case-source.tex
\begin{MintedVerbatim}[commandchars=\\\{\}]
\PYG{err}{@@}\PYG{+w}{ }\PYG{l+m+mi}{\PYGZhy{}273}\PYG{p}{,}\PYG{l+m+mi}{6}\PYG{+w}{ }\PYG{o}{+}\PYG{l+m+mi}{273}\PYG{p}{,}\PYG{l+m+mi}{7}\PYG{+w}{ }\PYG{err}{@@}\PYG{+w}{ }\PYG{k+kt}{void}\PYG{+w}{ }\PYG{n}{scriptingRelease}\PYG{p}{(}\PYG{k+kt}{int}\PYG{+w}{ }\PYG{n}{async}\PYG{p}{)}\PYG{+w}{ }\PYG{p}{\PYGZob{}}
\PYG{+w}{    }\PYG{k}{if}\PYG{+w}{ }\PYG{p}{(}\PYG{n}{async}\PYG{p}{)}
\PYG{+w}{        }\PYG{n}{freeLuaScriptsAsync}\PYG{p}{(}\PYG{n}{lctx}\PYG{p}{.}\PYG{n}{lua\PYGZus{}scripts}\PYG{p}{);}
\PYG{+w}{    }\PYG{k}{else}
\PYG{+w}{         }\PYG{n}{dictRelease}\PYG{p}{(}\PYG{n}{lctx}\PYG{p}{.}\PYG{n}{lua\PYGZus{}scripts}\PYG{p}{);}
\PYG{+w}{     }\PYG{n}{lctx}\PYG{p}{.}\PYG{n}{lua\PYGZus{}scripts\PYGZus{}mem}\PYG{+w}{ }\PYG{o}{=}\PYG{+w}{ }\PYG{l+m+mi}{0}\PYG{p}{;}
\PYG{o}{+}\PYG{+w}{    }\PYG{n}{lua\PYGZus{}gc}\PYG{p}{(}\PYG{n}{lctx}\PYG{p}{.}\PYG{n}{lua}\PYG{p}{,}\PYG{+w}{ }\PYG{n}{LUA\PYGZus{}GCCOLLECT}\PYG{p}{,}\PYG{+w}{ }\PYG{l+m+mi}{0}\PYG{p}{);}
\PYG{+w}{     }\PYG{n}{lua\PYGZus{}close}\PYG{p}{(}\PYG{n}{lctx}\PYG{p}{.}\PYG{n}{lua}\PYG{p}{);}
\PYG{+w}{ }\PYG{p}{\PYGZcb{}}
\end{MintedVerbatim}

%% file: minted-cache/case-binary.tex
\begin{MintedVerbatim}[commandchars=\\\{\}]
\PYG{k+kt}{void}\PYG{+w}{ }\PYG{n+nf}{FUN\PYGZus{}00459e80}\PYG{p}{(}\PYG{k+kt}{int}\PYG{+w}{ }\PYG{n}{param\PYGZus{}1}\PYG{p}{)\PYGZob{}}
\PYG{+w}{    }\PYG{p}{...}
\PYG{+w}{    }\PYG{n}{local\PYGZus{}1c}\PYG{+w}{ }\PYG{o}{=}\PYG{+w}{ }\PYG{p}{(}\PYG{n}{undefined4}\PYG{p}{)}\PYG{o}{*}\PYG{p}{(}\PYG{n}{undefined8}\PYG{+w}{ }\PYG{o}{*}\PYG{p}{)(}\PYG{o}{*}\PYG{p}{(}\PYG{k+kt}{long}\PYG{+w}{ }\PYG{o}{*}\PYG{p}{)(}\PYG{n}{lVar1}\PYG{+w}{ }\PYG{o}{+}\PYG{+w}{ }\PYG{l+m+mh}{0x20}\PYG{p}{)}\PYG{+w}{ }\PYG{o}{+}\PYG{+w}{ }\PYG{l+m+mh}{0x18}\PYG{p}{);}
\PYG{o}{+}\PYG{+w}{   }\PYG{n}{lua\PYGZus{}gc}\PYG{p}{(}\PYG{n}{lVar1}\PYG{p}{,}\PYG{l+m+mi}{2}\PYG{p}{,}\PYG{l+m+mi}{0}\PYG{p}{);}
\PYG{+w}{    }\PYG{n}{lua\PYGZus{}close}\PYG{p}{(}\PYG{n}{lVar1}\PYG{p}{);}
\PYG{p}{\PYGZcb{}}
\end{MintedVerbatim}

%% file: sections/6-Discussion.tex
\section{Threats to Validity}
\noindent\textbf{Threats to internal validity.}
Potential internal threats stem from the LLM-based validator and the context-aware filter.

The first threat stems from the non-determinism and sensitivity of LLM outputs.
To improve reliability, we adopt a structured prompting strategy that combines Chain-of-Thought reasoning with few-shot examples, guiding the model toward more consistent outputs.
In addition, we iteratively refine and validate prompts through repeated experiments to ensure their effectiveness and robustness.

The second threat relates to the effectiveness of the context-aware filter, which depends on reconstructing the structural information of binary files.
While the absence of debugging symbols and the removal of unused functions do not significantly affect this process, enabling link-time optimization (LTO) may reorder functions across translation units, potentially weakening the filter.
However, as LTO is not enabled by default in GCC or Clang and remains uncommon in real-world systems~\cite{ToolChainLTO,openeuler}, its practical impact is likely limited.

\noindent\textbf{Threats to external validity.}
Potential externa threats arise from datasets construction and compilation settings.

The first threat relates to the dataset.
The dataset may not fully represent all CVEs and build environments. We mitigate this threat by evaluating VEGETA on two public datasets containing over 500 CVEs compiled under diverse settings. To avoid data leakage from the Arch Linux training corpus, we manually verify that test CVEs and their affected versions are absent from the versions available in Arch Linux.

The second threat concerns the diversity of compilation settings and platforms.
The BinXray dataset contains 479 CVEs compiled with GCC using the default \texttt{O2} optimization level, while the PS3 dataset includes 62 CVEs compiled with both GCC and Clang under four optimization levels (\texttt{O0}--\texttt{O3}), resulting in eight binary variants per CVE.
These datasets enable us to evaluate robustness across compilers and optimization levels on the x86-64 architecture.

%% file: sections/7-related_work.tex
\section{Related Work}

\subsection{Similarity-based Vulnerability Detection}
Similarity-based vulnerability detection can be divided into binary-to-binary and binary-to-source code matching.

Binary-to-binary approaches represent functions using assembly instructions~\cite{ding2019asm2vec,zuo2019neural}, control-flow graphs~\cite{xu2017neural,gao2018vulseeker,wang2023sem2vec,yu2020order}, instruction sequences~\cite{wang2022jtrans,yang2021codee}, basic blocks~\cite{xu2020patch,xu2023patchdiscovery}, symbolic execution traces~\cite{zhan2024ps3}, or intermediate representations~\cite{zhan2024react}. Other methods measure pseudocode differences~\cite{duan2020deepbindiff,gao2024sigmadiff} or fine-tune pre-trained models on pseudocode~\cite{wang2024cebin,luo2023vulhawk}. Although these methods achieve strong binary similarity performance, searching against large binary corpora limits their scalability for practical vulnerability detection.

Binary-to-source approaches match binaries with source code through syntactic features~\cite{miyani2017binpro,yuan2019b2sfinder}, neural representations~\cite{yu2020codecmr}, or intermediate representations~\cite{gui2022cross}. They have also been applied to Java binaries~\cite{dai2020bscout}, obfuscated Android applications~\cite{xie2023precise}, and fine-grained vulnerability semantics~\cite{pan2024ppt4j}. However, many existing approaches rely on debugging information and are difficult to apply to stripped binaries. In contrast, \tool does not require debugging information and improves vulnerability detection on stripped binaries.

\subsection{SCA-based Vulnerability Detection}
Software Component Analysis (SCA) detects vulnerabilities introduced by third-party libraries (TPLs)~\cite{zhao2023software} and is widely adopted in commercial tools~\cite{OWASP,DEEPBITS,Blackduck}. Prior studies identify reused components through hierarchical indexing~\cite{duan2017identifying}, semantic modules~\cite{yang2022modx}, multi-level birthmarks~\cite{xu2021interpretation}, function-level TPL origin analysis~\cite{jiang2023third}, symbol and code-change analysis~\cite{dong2024libvdiff}, or binary-to-source matching~\cite{jiang2024binaryai}.

However, SCA-based approaches primarily identify vulnerable components and cannot precisely locate vulnerable functions or reliably distinguish patched from unpatched code. In contrast, \tool performs function-level detection, reducing false positives caused by manually patched code and facilitating vulnerability verification.

%% file: sections/8-conclusion.tex
\section{Conclusion}
In this paper, we propose \tool, a binary-to-source binary vulnerability detection approach designed to address the scalability limitations of existing binary-to-binary matching techniques.
Specifically, \tool first trains a binary-to-source alignment model to retrieve the possible vulnerability for the binary functions.
Following that, it uses a context-aware vulnerability filter to eliminate false positive cases and uses an LLM-based validator to further distinguish patched/unpatched cases. 
Through evaluations on two datasets, we demonstrate that \tool outperforms state-of-the-art baselines across various scenarios, including coarse-grained binary vulnerability detection and fine-grained vulnerable function retrieval. 
finally, we showcase that \tool successfully detects two newly exploited vulnerabilities, highlighting its practicality and effectiveness in real-world applications.